\documentclass[%
frontmatterverbose, 
 amsmath,amssymb,
 aps,
 pra,
 10pt,
twocolumn,
]{revtex4-2}

\usepackage[english]{babel}

\usepackage{graphicx} 

\usepackage{uniinput}
\usepackage{tikz}
\usepackage[compat=0.8]{yquant}
\usetikzlibrary{fit,quotes,arrows,shapes.geometric}

    \pgfdeclareshape{yquant-multictrlshape}{
   \inheritsavedanchors[from=yquant-circle]%
   \foreach \anc in {center, north, north east, east, south east, south, south west, west, north west} {%
      \inheritanchor[from=yquant-circle]{\anc}%
   }%
   \inheritanchorborder[from=yquant-circle]%
   \backgroundpath{%
      \pgfpathmoveto{\pgfqpoint{-0.707107\dimexpr\xradius\relax}{-0.707107\dimexpr\yradius\relax}}%
      \pgfpathlineto{\pgfqpoint{0.707107\dimexpr\xradius\relax}{0.707107\dimexpr\yradius\relax}}%
      \pgfpathellipse{\pgfpointorigin}%
                     {\pgfqpoint{\xradius}{0pt}}%
                     {\pgfqpoint{0pt}{\yradius}}%
   }%
   \inheritclippath[from=yquant-circle]%
}

\yquantset{multictrl/.style={every control/.style={shape=yquant-multictrlshape,radius=1.05mm}}}

\yquantset{
  maybe cnot/.style={
    operator style={
      label={[
        font=\scriptsize,
        inner sep=0pt,
        label distance=-1.5pt,
        xshift=.3pt,
        yshift=.3pt
      ]45:{$?$}}
    }
  }
}

\yquantset{
   operators/every control box/.style={/yquant/operators/every rectangular box},
   operators/every control box/.append style={rounded corners}
}
\makeatletter
\yquant@langhelper@declare@command@uncontrolled%
   {controlbox}%
   \yquant@register@get@allowmultitrue%
   {%
      \expandafter\yquant@prepare@injection%
         \expandafter{\yquant@lang@attr@value}%
         {/yquant/operators/every control box}%
   }
\makeatother

\usepackage{bbold}
\usepackage{braket}
\usepackage{xcolor}
\definecolor{riverlane_green}{RGB}{0, 111, 98}
\definecolor{riverlane_light_green}{RGB}{0, 150, 143}
\definecolor{riverlane_orange}{RGB}{255, 117, 0}
\definecolor{riverlane_red}{RGB}{220, 68, 5}
\definecolor{riverlane_pink}{RGB}{207, 111, 127}
\usepackage{hyperref}
\hypersetup{
  colorlinks   = true, 
  urlcolor     = riverlane_green, 
  linkcolor    = riverlane_green, 
  citecolor   = riverlane_green  
}

\begin{document}

\title{Cheaper quantum lookup table (QROM) using sequences of \texorpdfstring{$T$}{T} rotations}
\author{Christoph Sünderhauf}
\email{christoph.sunderhauf@riverlane.com}
\affiliation{Riverlane, Cambridge, CB2 3BZ, UK}
\date{\today}

\begin{abstract}
Quantum lookup tables are an indispensable component and frequent bottleneck in many quantum algorithms, loading data such as Hamiltonians and other matrices.
Here, we present a conceptually new method to reduce $T$ count, when using clean ancilla qubits. Rather than writing output bits with controlled $X$ gates as in prior methods (eg QROAM), it constructs them as sequences of $T$ and $S$ rotation gates.
This undercuts the $T$ counts of prior methods at equal ancilla count. The new circuit immediately reduces the resource estimates of quantum chemistry, block encoding, and other quantum algorithms.
\end{abstract}

\maketitle


\section{Introduction}

In quantum computing, quantum lookup tables (LUTs) are a fundamental circuit component for algorithms of many domains. LUTs map an address index $k<N$ to a corresponding output value $a_k$ of $B$ bits,
\begin{equation}
    \ket{k}\ket{0}^{\otimes B} \mapsto \ket{k}\ket{a_k},
    \label{eq:lut}
\end{equation}
and can be queried in superposition and with entangled indices, making them a key tool for data loading.
Block encodings of Hamiltonians \cite{low_hamiltonian_2019,von_burg_quantum_2021,lee_even_2021,ivanov_quantum_2023} and other matrices \cite{chakraborty_power_2019,clader_quantum_2022,sunderhauf_block-encoding_2024,lapworth_sparse_2026}, state preparation \cite{low_trading_2024,babbush_encoding_2018}, and more depend on quantum lookup tables.
In fact, algorithms ranging from quantum chemistry simulations to computational fluid dynamics can be bottlenecked by lookup tables.
Therefore, considerable effort has gone into reducing their $T$ cost, even at the expense of additional clean or dirty ancilla qubits \cite{low_trading_2024,berry_qubitization_2019}. The most recent advances reduced the cost of lookup tables assisted by dirty ancillas \cite{motlagh_halving_2026,motlagh_dense_2026}.
Yet, as lookup tables often have the highest ancilla requirement of all components of a quantum algorithm, clean ancilla qubits are generally available \cite{lee_even_2021}.

\section{Lookup table based on \texorpdfstring{$T$}{T} gates}

This work presents a new quantum lookup table assisted by clean ancilla qubits. It can act as a drop-in replacement for previous methods, which were primarily based on Toffoli gates. In contrast, this lookup table is based on an entirely different concept, building the desired outputs through sequences of single-qubit rotations. These directly use $T$ gates ($T=e^{i\pi/8}R_Z(π/4)$), leading to a reduction in $T$ count at equal number of ancillas. Table~\ref{tab:comparison} summarizes the $T$ costs of the proposed method and previous approaches, and Fig.~\ref{fig:space-time} shows a space-time trade-off comparison.
All of these approaches follow the cost model in which $T$ count determines the runtime and each Toffoli gate can be implemented with 4 $T$ gates \cite{jones_low-overhead_2013,gidney_halving_2018}, as is the case, for example, in Pauli-based computation \cite{litinski_game_2019}.

As in SELECT-SWAP \cite{low_trading_2024} (SEL-SWAP, also dubbed QROAM \cite{berry_qubitization_2019}), the index register is split into two registers of dimension $N/λ$ ($\ket{i}$) and $λ$ ($\ket{j}$), where $λ$ controls the space-time trade-off between ancilla and $T$ count.
Here the ancilla count is $λ$ (plus those for the unary iteration), unlike previous methods, whose ancilla count additionally depends on the output bit length $B$.
In the simplest case, both register dimensions are powers of two. More generally, splitting into any positive integers $λ$ and $N/λ$ is possible. 
If $N$ does not have factors near the desired space-time trade-off, $N$ can simply be slightly increased, adding higher bogus addresses.
The main text presents $N/λ$ even, see footnote \footnote{For odd $N/λ$, the replacement
\begin{equation*}
\begin{tikzpicture}
\begin{yquant}
qubit {} a;
qubit {} b;
box {$R_Z(π/2)$} b ~ a;
text {$\ \to\ $} (-);
cnot b | a;
box {$R_Z(π/4)$} b;
cnot b | a;
\end{yquant}
\end{tikzpicture}
\end{equation*}
can be performed at the beginning of the circuit. Then the linear system Eq.~\eqref{eq:linear_system} is different, with alternating $\pmπ/4$ instead of alternating $π/2$ and 0, but the solutions Eq.~\eqref{eq:alphas} are the same. The $R_z(π/4)$ can be implemented, up to global phase, with a single $T$ gate, saving one $T$ gate per output qubit compared to the even case.\\
Furthermore, the parity of $N/λ$ can effectively be changed by increasing the $i$ register's dimension by one, setting the excess output $a_{i=N/λ,j,b}$ arbitrary, for example 0.
} for odd $N/λ$. 

The new $T$-gate-based lookup table generates output bits $a_{i,j,b}$ ($b<B$) as $Z$ rotations, either $R_Z(0) = \mathbb{1}$ or $R_Z(π) = -i Z$. The LUT's action is
\begin{equation}
    \sum_{i=0}^{N/λ-1}\sum_{j=0}^{λ-1}\ket{i}\!\ket{j}\!\bra{i}\!\bra{j}\,\otimes \bigotimes_{b=0}^{B-1}
    R_Z(πa_{i,j,b}).
\end{equation}
The $Z$-basis action can easily be converted to the usual convention (Eq.~\eqref{eq:lut}) of producing output qubits $\ket{a_{i,j,b}}$ by using Clifford gates to switch to the $X$ basis and remove the extra phase:
\begin{equation}
    SH\,R_Z(πa_{i,j,b})\,H\ket{0} = \ket{a_{i,j,b}}.
    \label{eq:rz_to_x_basis}
\end{equation}

\section{Circuit construction}

\begin{figure*}[htbp]
\begin{tikzpicture}
    \begin{yquant}
    
    qubit {control} ctr; 

    qubit {} ireg3;
    qubit {} ireg2;
    qubit {} ireg1; 
    [register/minimum depth=10pt]
    qubit {} ireg;

    init {input $\ket{i}$\\\footnotesize $\log_2(N/λ)\text{ qubits}$} (ireg,ireg1, ireg2,ireg3);

    discard ireg1;
    
    qubit {iterator qubit} iter;
    discard iter;

    qubit {} out[3];
    init {out${}_{b=0}$} out[0];
    init {$\vdots\ $} out[1];
    init {out${}_{b=B-1}$} out[2];
    discard out[1];

    qubit {input $\ket{j}$} jreg;

    ["north:$\log_2λ$" {font=\protect\footnotesize, inner sep=0pt}]
    slash jreg;

    qubit {} uenc[4];

    init {clean ancillas $\ket{0}$\\\footnotesize $λ\text{ qubits}$} (uenc);
    
    
    
    discard uenc[2];
    text {$\vdots$} uenc[2];

    cnot uenc[0] | ctr;

    text {$\vdots$} ireg1;

    [multictrl]
    box {SWAP to \\ unary \\ encoding\\ of $j$} (uenc) ~ jreg;

    box {$R_Z(π/2)$} out ~ ireg;
    

    X out;

    align iter, out;
    
    text {$\vdots$} out[1], uenc[2];

    [name=iterstart]
    init iter | ireg;
    
    [name=i0cnot]
    cnot out | iter;
    \node[font=\protect\footnotesize, anchor=south,outer ysep = -2pt] at (i0cnot-p0.north) {$i=0$};
    discard iter | ireg;



    [operator style={sharp corners}]
    controlbox {$R_Z(α_{i,j,b})$} out;
    [operator style={rounded corners=5pt}]
    box {In $j$} (uenc) | out;

    align -;
    text {$\vdots$} uenc[2], out[1];

    init iter | ireg;
    [name=i1cnot]
    cnot out | iter;
    \node[font=\protect\footnotesize, anchor=south,outer ysep = -2pt] at (i1cnot-p0.north) {$i=1$};
    discard iter | ireg;

    [operator style={sharp corners}]
    controlbox {$R_Z(α_{i,j,b})$} out;
    [operator style={rounded corners=5pt}]
    box {In $j$} (uenc) | out;
    
    align -;
    text {$\cdots$} -;
    
    init iter | ireg;
    [name=i3cnot]
    cnot out | iter;
    \node[font=\protect\footnotesize, anchor=south, outer ysep=-3pt, xshift=10pt] at (i3cnot-p0.north) {$i=N/λ-1$};
    hspace {25pt} iter;
    
    [name=iterend]
    discard iter | ireg3;

    [operator style={sharp corners}]
    controlbox {$R_Z(α_{i,j,b})$} out;
    [operator style={rounded corners=5pt}]
    box {In $j$} (uenc) | out;
    
    text {$\vdots$} uenc[2], out[1], ireg1;
    
    \end{yquant}
    
\coordinate (box left)  at ([xshift=0pt,yshift=0pt]iterstart-p0.center);
\coordinate (box right) at ([xshift=0pt,yshift=0pt]iterend-p0.center);
    \node[
  draw=gray!70,
  fill=gray!5,
  rounded corners,
  fit=(box left) (box right),
  label=center:{In $i$: unary iteration}
] {};

\end{tikzpicture}
\caption{Circuit diagram of the new quantum lookup table. The input register $\ket{i}$ (dimension $N/λ$) applies $X$ gates to the output qubits via a unary iteration, while the input register $\ket{j}$ (dimension $λ$) is converted into a unary encoding in the $λ$ ancilla qubits. The unary encoding is then used to multiplex classically precomputed rotation angles $α_{i,j,b}$ (Eq.~\eqref{eq:alphas}): While the indices $i<N/λ$ and $b<B$ of $α_{i,j,b}$ are determined by the horizontal and vertical location in the circuit, the index $j<λ$ corresponds to multiplexing on the unary encoding. Each multiplexed rotation can be implemented with one $T$ gate as in Fig.~\ref{fig:alpha circuit}. The rotation sequence on each output qubit results in $R_Z(0)$ or $R_Z(π)$, depending on the desired output bit $a_{i,j,b}$, see Eq.~\eqref{eq:linear_system}. \label{fig:circuit}}
\end{figure*}
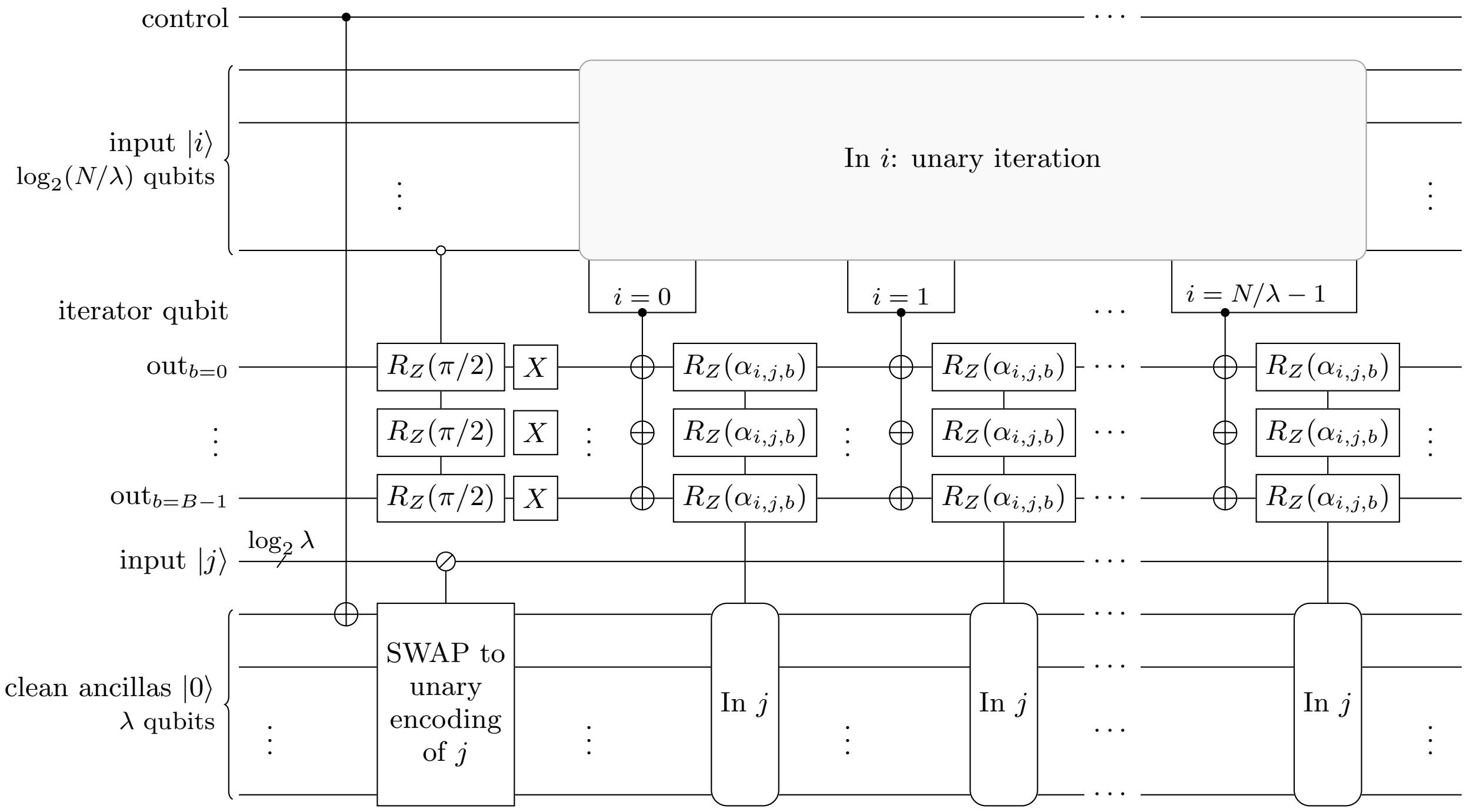

The circuit is shown in Fig.~\ref{fig:circuit}.  The total desired $Z$ rotation angle $πa_{i,j,b}$ on each output qubit $b$ is built as the sum of $Z$ rotation angles on that qubit. For all even $i$, a $π/2$ rotation is applied initially. This can be performed at a cost of 2 $T$ gates per output qubit, up to a global phase:
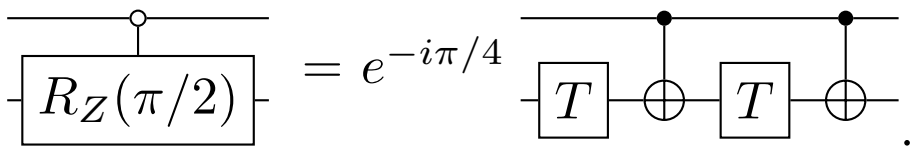
\begin{equation}
\begin{tikzpicture}
\begin{yquant}
qubit {} a;
qubit {} b;
box {$R_Z(π/2)$} b ~ a;


text {\ =\ $e^{-iπ/4}$} (-);
box {$T$} b;
cnot b | a;
box {$T$} b;
cnot b | a;
\end{yquant}
\end{tikzpicture}.
\end{equation}
Then, together with the initial $X$ gates, the unary iteration \cite{babbush_encoding_2018} causes a particular pattern of signs by conjugating $Z$ rotations with $X$ gates:
\begin{align}
    πa_{0,j,b} &= \frac{π}{2}  + α_{0,j,b} + α_{1,j,b} +\cdots +α_{N/λ-1,j,b}, \notag\\
    πa_{1,j,b} &= \hphantom{\frac{π}{2}} - α_{0,j,b} + α_{1,j,b}+\cdots +α_{N/λ-1,j,b},\notag\\
    πa_{2,j,b} &= \frac{π}{2} - α_{0,j,b} - α_{1,j,b}+\cdots +α_{N/λ-1,j,b},\notag\\
    &\ \,\vdots \label{eq:linear_system}\\
    πa_{N/λ-1,j,b} &= \hphantom{\frac{π}{2}}- α_{0,j,b} - α_{1,j,b} -\cdots +α_{N/λ-1,j,b}.\notag
\end{align}
The linear system admits the solution
\begin{align}\label{eq:alphas}
    α_{i,j,b} &= π\frac{a_{i,j,b} - a_{i+1,j,b}}{2} + (-1)^{i+1}\frac{π}{4} \notag\\
    &\qquad \text{for}\ i<N/λ-1,\ \text{and}\\
    α_{N/λ-1,j,b} &= π\frac{a_{N/λ-1,j,b} + a_{0,j,b}}{2} - \frac{π}{4}.\notag
\end{align}
In particular, all rotation angles $α_{i,j,b}$ are constrained to four distinct values
\begin{equation}
    α_{i,j,b} \in \{-\frac{3π}{4},-\frac{π}{4},\frac{π}{4},\frac{3π}{4} \} = \{\pm \frac{π}{2}\pm\frac{π}{4}\}
\end{equation}
that can be implemented, up to a global phase, with a single $S=e^{iπ/4}R_Z(+\frac{π}{2})$ gate and a single $T=e^{iπ/8}R_Z(+\frac{π}{4})$ gate, each surrounded by $X$ gates if a negative sign is required.

\begin{figure*}[htbp]
\begin{minipage}{\linewidth}
{\raggedright\textbf{(a)}\par}
\centering
\scalebox{1}{
\begin{tikzpicture}
\begin{yquant}

qubit {out} out;
qubit {} anc0;
qubit {} anc1;
qubit {} anc2;
qubit {} anc3;

init {unary\\ encoding\\ of $j$} (anc0, anc1, anc2, anc3);
discard anc2;

text {$\vdots$} anc2;
align -;

[operator style={sharp corners}]
controlbox {$R_Z(α_{i,j,b})$} out;
[operator style={rounded corners=5pt}]
box {In $j$} (anc0,anc1,anc2,anc3) | out;

text {\ = \ } (-);


[maybe cnot]
cnot out | anc0;
[maybe cnot]
cnot out | anc1;
align anc2, out;
text {$\cdots$} out;
text {$\ddots$} anc2;
[maybe cnot]
cnot out | anc3;
box {$XSX$} out;

[maybe cnot]
cnot out | anc0;
[maybe cnot]
cnot out | anc1;
align anc2, out;
text {$\cdots$} out;
text {$\ddots$} anc2;
[maybe cnot]
cnot out | anc3;

box {$T$} out;

[maybe cnot]
cnot out | anc0;
[maybe cnot]
cnot out | anc1;
align anc2, out;
text {$\cdots$} out;
text {$\ddots$} anc2;
[maybe cnot]
cnot out | anc3;
\end{yquant}
\end{tikzpicture}
}
\end{minipage}

\vspace{1em}
\begin{minipage}{\linewidth}
{\raggedright\textbf{(b)}\par}
\centering
\begin{tabular}{r|c@{\hspace{1em}}c@{\,}c@{\,}c@{\,}c@{\,}c@{\hspace{1em}}c|c@{\hspace{1em}}c@{\,}c@{\,}c@{\,}c@{\,}c@{\hspace{1em}}c}
    $α_{i,j,b}$ & \multicolumn{7}{c|}{even $i$ (and $i=N/λ-1$)} & \multicolumn{7}{c}{odd $i$ (except $i=N/λ-1$)} \\
    \hline
    $-3π/4$ & & $X$ & $T$ & $X$ & $(XSX)$ & & & & & $(XTX)$ & $X$ & $S$ & $X$ & \\
    $-π/4$ & & & $T$ & & $(XSX)$ & && & $X$ & $(XTX)$ & & $S$ & $X$ & \\
    $π/4$ && $X$ & $T$ & & $(XSX)$ & $X$ & && & $(XTX)$ & & $S$ & & \\
    $3π/4$ & & & $T$ & $X$ & $(XSX)$ & $X$  && & $X$ & $(XTX)$ & $X$ & $S$ & &
\end{tabular}
\end{minipage}
\caption{\label{fig:alpha circuit}\textbf{(a)} Circuit for implementing the $R_Z(α_{i,j,b})$ rotations multiplexed on $j$. The unary encoding register contains all $\ket{0}$ qubits, except for the $j$'th qubit which is set to $\ket{1}$. CNOTs are applied from the corresponding unary encoding qubit to yield the desired precomputed angle (Eq.~\eqref{eq:alphas}) using the gate sequences in (b). This circuit is for even $i$ (and $i=N/λ-1$); odd $i$ instead uses $S$ and $XTX$ in place of $XSX$ and $T$. \textbf{(b)} Gate sequences implementing each rotation angle $α_{i,j,b}$ for even and odd $i$, where $X$ gates are implemented by the CNOTs in (a). Each sequence equals $e^{i3π/8}R_Z(α_{i,j,b})$ with a global phase.}
\end{figure*}

These rotations multiplexed on $j$ can be implemented efficiently by computing a unary encoding (one-hot encoding) of $j$ into the $λ$ ancilla qubits once, as indicated in Fig.~\ref{fig:circuit}. When the overall control qubit is on, the unary encoding is prepared with a series of $λ-1$ controlled SWAP gates to move the $\ket{1}$ to the $j$'th qubit, and can be uncomputed with measurements and Clifford gates at the end of the LUT \cite{berry_qubitization_2019}.
Each of the $BN/λ$ multiplexed rotations is implemented with a single $S$ gate and a single $T$ gate on the output qubit.
The rotation angle is selected with CNOTs from the unary encoding, as shown in Fig.~\ref{fig:alpha circuit}.

When the overall control qubit is off, the unary encoding is not prepared, as the CSWAPs act only on $\ket{0}$ ancillas, Fig.~\ref{fig:circuit}. None of the CNOT gates in Fig.~\ref{fig:alpha circuit}(a) are triggered. Thanks to the slightly different gate sequences (Fig.~\ref{fig:alpha circuit}(b)) used for even $i$ (and $i=N/λ-1$) and odd $i$, the implemented rotation angles are $-π/4$ and $π/4$, respectively. Consequently, all output bits $a_{i,j,b}$ are zero. Importantly, the global phase of the circuit is truly global, independent of control on or off.
Controlled and uncontrolled versions of the LUT simply differ by an initial CNOT gate.
Some Clifford savings could be achieved by using CZ gates instead of CNOT$\,S\,$CNOT gates to yield a $π$ rotation angle difference, or by commuting and canceling some CNOT gates through the $X$ gates applied with the unary iteration.

\section{Cost comparison}

The $T$ count is
\begin{equation}
\begin{split}
&
2B + 4(N/λ-2) + 4(λ-1) + BN/λ \\
&\qquad
= \left(1+\frac{4}{B}\right)BN/λ +4λ+2B-12,
\end{split}
\label{eq:tcount}
\end{equation}
made up of the initial controlled $π/2$ rotations  for even $N/λ$ (or cost $B$ for odd $N/λ$, see footnote~\cite{Note1}), unary iteration over $\ket{i}$, preparation of the unary encoding of $\ket{j}$, and the dominant cost contribution: the $T$ gates on the $B$ output qubits for the multiplexed rotations. The clean ancilla count is
\begin{equation}
λ + \lceil \log_2 N/λ \rceil,
\label{eq:ancillas}
\end{equation}
for the ancilla qubits in the unary encoding and for the unary iteration, including the iterator qubit explicitly shown in Fig.~\ref{fig:circuit}.

The $T$ count of the present construction is compared with prior methods at equal ancilla count in Table~\ref{tab:comparison} (leading orders only), and a complete space-time trade-off example is shown in Fig.~\ref{fig:space-time} using full formulas, as provided in  Appendix~\ref{app:full-costs}.

For the comparison at equal ancilla count $λ$ in Table~\ref{tab:comparison}, different space-time trade-off parameters are chosen, since the present construction requires only $λ$ ancillas, independent of the number of output qubits, in contrast to prior methods.
Typically, the output bit length $B$ is determined by the precision required for the application at hand, $B=\log_2(1/ε)$, and can be, for example, 10 or 20 bits, $4/B\ll1$.
In the regime of restricted (and equal) ancilla count $λ\ll BN/λ$ this underpins a nearly four-fold reduction in $T$ gates compared to prior lookup tables with clean ancilla (SEL-SWAP). Another advantage is that uncomputation of the ancilla qubits (unary encoding) can be performed with measurements and Clifford gates only, in contrast to SEL-SWAP table lookups.
Compared with the most recent methods using dirty ancilla qubits \cite{motlagh_dense_2026}, the new method restores the factor-of-2 reduction in leading $T$ count seen between the clean and dirty SEL-SWAP constructions, and has considerably lower subleading terms.

Meanwhile, Fig.~\ref{fig:space-time} shows a full space-time trade-off for the different methods, at example parameters $N=10^6$ and $B=20$. It uses the full formulas of Appendix~\ref{app:full-costs}. It illustrates that the new method achieves the best space-time performance, apart from plain unary iteration at low ancilla count.

\begin{table}[htbp]
\centering
\begin{tabular}{@{}l r@{\,}c@{\,+\,}r@{\,}l@{}}
\hline\hline
Method & \multicolumn{4}{c}{$T$ count at $λ$ ancillas} \\
\hline
\multicolumn{5}{l}{\textit{Clean ancilla qubits}} \\

SEL-SWAP/QROAM \cite{low_trading_2024,berry_qubitization_2019} & $4$ & $BN/λ$ & $4$ & $λ$ \\
\textbf{$T$-gate-based [this work]} & {\boldmath$(1{+}4/B)$} & {\boldmath$BN/λ$} & {\boldmath$4$} & {\boldmath$λ$} \\[1ex]
\multicolumn{5}{l}{\textit{Dirty ancilla qubits}} \\
SEL-SWAP/QROAM \cite{low_trading_2024,berry_qubitization_2019} & $8$ & $BN/λ$ & $16$ & $λ$ \\
SEL-COPY seq. \cite{motlagh_halving_2026} & $4(1{+}1/B)$ & $BN/λ$ & $8(B{+}1)$ & $λ$ \\
dense encoding seq. \cite{motlagh_dense_2026} & $2(1{+}1/B)$ & $BN/λ$ & $12(B{+}1)$ & $λ$ \\
\hline\hline
\end{tabular}
\caption{Comparison of leading order $T$ count for different quantum lookup table constructions, for $N$ entries of $B$ bits each. To ensure equal ancilla count $λ$, trade-off parameters chosen are $k=λ/B$ for SEL-SWAP methods and $L=λ$ for the sequential methods. (See Appendix~\ref{app:full-costs} for full cost formulas.) The sequential methods use a packet width $μ=1$ which is optimal for small/restricted ancilla count. Each Toffoli gate is counted as 4 $T$ gates. Leading orders in $N/λ$ and $λ$ are shown.}
\label{tab:comparison}
\end{table}

\begin{figure}[htbp]
\centering
\providecommand{\mathdefault}[1]{#1}  
\input{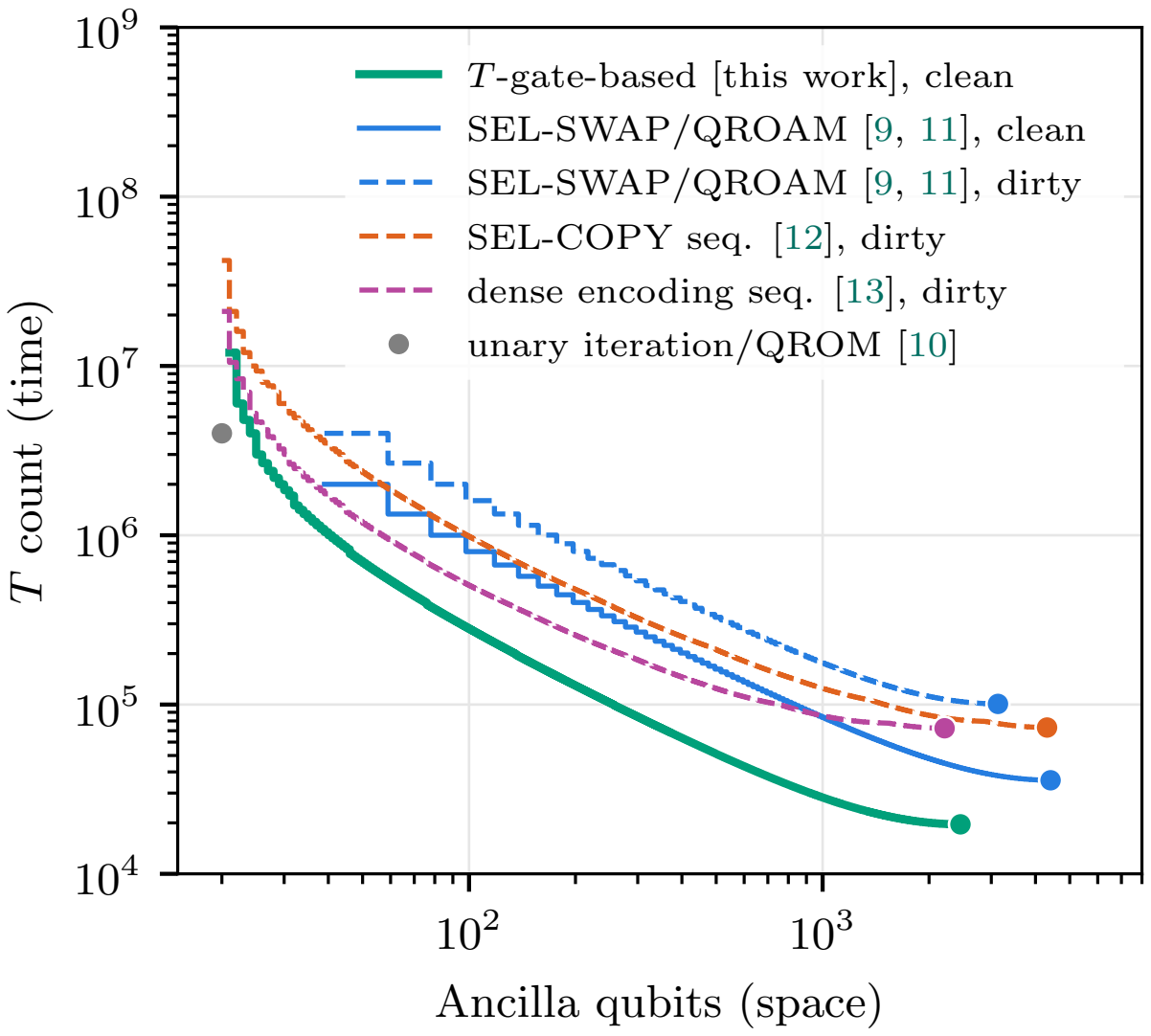}  
\caption{Space-time trade-off of quantum lookup tables with $N=10^6$ entries of $B=20$ bits, using the full cost formulas of Table~\ref{tab:full-costs}. For each ancilla count (including clean qubits for the unary iteration components, excluding the $B$ output qubits), the lowest $T$ count achievable with at most that many ancillas is shown, optimizing over all integer trade-off parameters; the cost of splitting the address register for non-power-of-two parameters is neglected. Curves end at the minimum possible $T$ count (dots); additional ancillas do not reduce the $T$ count further.
The new $T$-gate-based lookup table achieves a smaller space-time volume than prior methods. See \cite{riverlane-blog} for an interactive version of this plot. }
\label{fig:space-time}
\end{figure}

\section{Conclusion and outlook}
This work introduced a new lookup table based on $T$ gates and clean ancilla qubits. Rather than loading bits by applying controlled $X$ gates, the method takes a new approach and leverages sequences of phase rotations using $T$ gates. The $T$-gate-based lookup table can serve as a drop-in replacement in all quantum algorithms using lookup tables assisted by clean ancillas, with a better space-time frontier (see Fig.~\ref{fig:space-time}) than previous methods. For example, this will impact costings in quantum chemistry \cite{lee_even_2021} and computational fluid dynamics \cite{lapworth_sparse_2026}, where the lookup table can be the dominant circuit element.

Recently, Ref.~\cite{khattar_leveraging_2026} introduced kickmix circuits, whose correctness can be verified efficiently on a classical computer. The aim is to enable automatic searches for more efficient circuit primitives for tasks such as lookup tables. Yet, the present construction is not a kickmix circuit, due to the Hadamard gates in Eq.~\eqref{eq:rz_to_x_basis}. (If the sequence of rotations were directly in the $X$ basis instead of the $Z$ basis, the $R_X(π/4)$ rotations would violate the kickmix restriction.) This is evidence that restricting to kickmix circuits excludes some improved circuit primitives.

Prior approaches write output bits to the ancilla register. Here, the ancilla register is only used for the unary encoding of $\ket{j}$. In particular, the unary encoding can be reused for later lookup tables on the same (partial) address. In such setups (like the space-efficient lookup in \cite{low_denser_2026}), avoiding recomputation of the ancilla qubits can lead to further $T$ savings.

The present method requires clean ancilla qubits. It is an open question whether the approach can be adapted to work with dirty ancilla qubits while maintaining the $T$ count advantage.

Finally, the method uses sequences of $\pm π/2$ and $\pm π/4$ rotations to effect $0$ or $π$ rotations on the output qubits. It might be interesting to explore whether using a larger set of rotations can lead to more possible output rotations, while retaining an advantage over combining the LUT with a phase gradient procedure.

\begin{acknowledgments}
The author thanks Jon Kunjummen and Marius Bothe for checking the method. AI (Claude) was used for light editing, Latex tables, generation of Fig.~\ref{fig:space-time}, Appendix~\ref{app:full-costs} and double-checking. The author conceived the idea, developed the method, and wrote the manuscript.
\end{acknowledgments}

\bibliography{references}

\clearpage
\onecolumngrid
\appendix

\section{Full cost formulas}
\label{app:full-costs}

Table~\ref{tab:full-costs} lists the full cost formulas of the various lookup table methods. These are used for comparison in Fig.~\ref{fig:space-time}, while Table~\ref{tab:comparison} shows leading terms only.

\begin{table*}[htbp]
\centering
\renewcommand{\arraystretch}{1.3}
\begin{tabular}{l l l l l}
\hline\hline
Method & \begin{tabular}[b]{@{}l@{}}Trade-off\\parameter\end{tabular} & $T$ count & \begin{tabular}[b]{@{}l@{}}Clean\\ancillas\end{tabular} & \begin{tabular}[b]{@{}l@{}}Dirty\\ancillas\end{tabular} \\
\hline
Unary iteration/QROM \cite{babbush_encoding_2018} & -- & $4N-4$ & $\lceil\log_2 N\rceil$ & 0 \\
\textbf{$T$-gate-based [this work]} & $λ$ (unary encoding) & $(B+4)\lceil N/λ\rceil+4λ+2B-12$\footnote{For even $\lceil N/λ\rceil$; for odd $\lceil N/λ\rceil$ the term $2B$ is replaced by $B$, see footnote~\cite{Note1}.} & $λ+\lceil\log_2\lceil N/λ\rceil\rceil$ & 0 \\
SEL-SWAP, clean \cite[Thm.~2]{berry_qubitization_2019} & $k$ (copies) & $4\lceil N/k\rceil+4B(k-1)$ & $B(k-1)+\lceil\log_2(N/k)\rceil$ & 0 \\
SEL-SWAP, dirty \cite[Thm.~1]{berry_qubitization_2019} & $k$ (copies) & $8\lceil N/k\rceil+16B(k-1)$ & $\lceil\log_2(N/k)\rceil$ & $B(k-1)$ \\
SEL-COPY seq.\ \cite[Eq.~(A1)]{motlagh_halving_2026} & \begin{tabular}[t]{@{}l@{}}$L$ (block size),\\$μ$ (packet width)\end{tabular} & \begin{tabular}[t]{@{}l@{}}$4\left(\lceil B/μ\rceil+1\right)\left(\lceil N/L\rceil+L-3\right)$\\$\;+\,4(B+μ)(L-1)$\end{tabular} & $\max\{\lceil\log_2(N/L)\rceil,\lceil\log_2 L\rceil\}$ & $μ(L-1)$ \\
Dense enc.\ seq.\ \cite[Eq.~(9)]{motlagh_dense_2026} & \begin{tabular}[t]{@{}l@{}}$L$ (block size),\\$μ$ (packet width)\end{tabular} & \begin{tabular}[t]{@{}l@{}}$4\left(\lceil B/μ\rceil+1\right)\left(\lceil N/2L\rceil+L-3\right)$\\$\;+\,8L(B+μ)$\end{tabular} & $\max\{\lceil\log_2\lceil N/2L\rceil\rceil,\lceil\log_2 2L\rceil\}$ & $μL$ \\
\hline\hline
\end{tabular}
\caption{Full cost formulas for quantum lookup tables with $N$ entries of $B$ bits, as used in Fig.~\ref{fig:space-time}. Ancilla counts exclude the $B$ clean output qubits required by all methods. Toffoli counts from the references are converted at 4 $T$ gates per Toffoli \cite{jones_low-overhead_2013,gidney_halving_2018}. The costs of the $T$-gate-based lookup table are those of Eqs.~\eqref{eq:tcount} and \eqref{eq:ancillas} with $N/λ$ rounded up. For all methods, the trade-off parameters $λ$, $k$ and $L$ can be any integer in their allowed range. Unless they are powers of 2, the address register must be split into quotient and remainder \cite{low_trading_2024}; this cost is neglected here. The bit-packet width $μ$ (output bits loaded per pass) is any integer $1\leμ\le B$. The leading-order terms correspond to Table~\ref{tab:comparison} with $λ\approx Bk$ for SEL-SWAP and $λ\approx L$ for SEL-COPY and dense encoding with $μ=1$, which is optimal for large $N$ \cite{motlagh_halving_2026}.}
\label{tab:full-costs}
\end{table*}

\end{document}